\documentclass{article}
\usepackage{spconf}
\usepackage{amsmath}
\usepackage{amssymb}
\usepackage{graphicx}
\usepackage{algorithm}
\usepackage{algpseudocode}
\usepackage{enumitem}
\usepackage{booktabs}
\usepackage{comment}
\usepackage{tikz}
\usepackage{cite}
\usepackage{bm}
\usetikzlibrary{arrows.meta,positioning,fit,backgrounds}
\makeatletter 
\renewcommand\section{\@startsection {section}{1}{\z@}%
  {-2.8ex\@plus -1ex\@minus -.2ex}{1.0ex\@plus .1ex}%
  {\normalfont\Large\bfseries}}
\renewcommand\subsection{\@startsection{subsection}{2}{\z@}%
  {-2.6ex\@plus -1ex\@minus -.2ex}{0.8ex\@plus .1ex}%
  {\normalfont\large\bfseries}}
\renewcommand\subsubsection{\@startsection{subsubsection}{3}{\z@}%
  {-3.25ex\@plus -1ex\@minus -.2ex}{1.1ex\@plus .1ex}%
  {\normalfont\normalsize\bfseries}}
\renewcommand\paragraph{\@startsection{paragraph}{4}{\z@}%
  {3.25ex\@plus1ex\@minus .2ex}{0.5em\@plus .1em}%
  {\normalfont\normalsize\itshape}}
\makeatother
\newcommand{\KSpeaker}{$S $}
\newcommand{\MMic}{$M $}

\newcommand{\SpeakerSignal}[1]{x_{#1}(t)}

\newcommand{\MicObservation}[1]{y_{#1}(t)}

\newcommand{\VCObservation}[1]{y_{#1}^{(\mathrm{vc})}(t)}

\newcommand{\RIR}[2]{h_{#1,#2}(t)}

\newcommand{\VC}[1]{\mathrm{VC}[#1]}

\newcommand{\STFT}[1]{\mathrm{STFT}[#1]}

\newcommand{\ObservationGraph}{\mathcal{G}}
\newcommand{\SpkNodeSet}{\mathcal V^{(\mathrm{spk})}}
\newcommand{\SpkMicEdgeSet}{\mathcal E^{(\mathrm{sm})}}
\newcommand{\MicNodeSet}{\mathcal V^{(\mathrm{mic})}}
\newcommand{\MicMicEdgeSet}{\mathcal E^{(\mathrm{mm})}}
\newcommand{\MMEdgeEmb}[2]{\bm{e}_{#1,#2}^{\mathrm{(mm)}}}
\newcommand{\MMEdgeEmbAgg}[1]{\tilde{\bm{e}}_{#1}^{\mathrm{(mm)}}}
\newcommand{\RoomAttributeG}{\bm{g}}

\newcommand{\EstSource}[1]{\hat{x}_{#1}(t)}
\newcommand{\EstRIR}[2]{\hat{h}_{#1,#2}(t)}
\newcommand{\EstMicObservation}[1]{\hat{y}_{#1}(t)}
\newcommand{\EstVCObservation}[1]{\hat{y}_{#1}^{(\mathrm{vc})}(t)}
\newcommand{\EstMag}[1]{\hat{\bm X}_{#1}}

\newcommand{\EstTDOA}[1]{\Delta\hat{\tau}_{#1}}
\newcommand{\TauMax}{\tau_\mathrm{max}}
\newcommand{\PropDecoder}{f_\mathrm{prop}}
\newcommand{\EdgeEmb}[2]{\bm{e}_{#1,#2}^{\mathrm{(sm)}}}
\newcommand{\EdgeEmbBar}[2]{\bar{\bm{e}}_{#1,#2}^{\mathrm{(sm)}}}

\newcommand{\GATHeadsNum}{H_\mathrm{gat}}

\newcommand{\GATCFARatio}{\rho}

\newcommand{\SpkSeq}[1]{\bm{V}_{#1}}
\newcommand{\CompressKernel}{k_\mathrm{c}}

\newcommand{\LossSep}{\mathcal{L}_\mathrm{sep}}
\newcommand{\LossPhaseOne}{\mathcal{L}_\mathrm{Phase1}}

\newcommand{\LossRemixMRSTFT}{\mathcal{L}_\mathrm{remix}^{\mathrm{MR\text{-}STFT}}}
\newcommand{\LossRemixIPD}{\mathcal{L}_\mathrm{remix}^{\mathrm{IPD}}}

\newcommand{\FracDelay}{\mathrm{FracDelay}}
\newcommand{\WtSep}{\lambda_\mathrm{sep}}

\newcommand{\WtMRSTFT}{\lambda_\mathrm{mrstft}}
\newcommand{\WtIPD}{\lambda_\mathrm{ipd}}
\newcommand{\IPDNormalize}{\operatorname{normalize}}
\newcommand{\PhaseAgree}[2]{\Xi\bigl(#1,#2\bigr)}
\newcommand{\IPDCrossSpec}[3]{\bm{C}_{#1,#2}^{(#3)}}
\newcommand{\IPDEnergyWeight}[3]{\bm{\gamma}_{#1,#2}^{(#3)}}
\newcommand{\IPDPairLoss}[3]{\ell_{#1,#2}^{(#3)}}
\newcommand{\ApplierInput}[1]{\tilde{x}_{#1}(t)}
\newcommand{\LossRIRSpec}{\mathcal{L}^{(h)}_\mathrm{mrstft}}
\newcommand{\LossEDC}{\mathcal{L}_\mathrm{edc}}
\newcommand{\LossRIRTDOA}{\mathcal{L}_\mathrm{tdoa}}
\newcommand{\LossRIRSparse}{\mathcal{L}_\mathrm{sparse}}

\makeatletter
\def\Concat(#1){\bigl[\cc@loop#1,\@nil\bigr]}
\def\cc@loop#1,#2\@nil{%
  #1%
  \def\cc@tmp{#2}%
  \ifx\cc@tmp\@empty
  \else
    \Vert\cc@loop#2\@nil
  \fi
}
\makeatother
\newcommand{\ConcatOp}{\mathop{\big\Vert}}

\newcommand{\Wq}{\bm{W}_q}
\newcommand{\Wk}{\bm{W}_k}
\newcommand{\We}{\bm{W}_e}
\newcommand{\Wv}{\bm{W}_v}
\newcommand{\Wr}{\bm{W}_r}
\newcommand{\Winj}{\bm{W}_\mathrm{inj}}

\newcommand{\softmax}{\operatorname{softmax}}

\title{
    Observation-Only Spatial Voice Conversion: 
    Joint Source and Propagation Estimation with Graph Neural Networks for SVC
}

\name{Xiaoyang Liu$^{1}$, Shinnosuke Takamichi$^{1,2}$}
\address{$^1$Keio University, Japan.\;$^2$The University of Tokyo, Japan\\
mux.xliu@keio.jp, shinnosuke\_takamichi@keio.jp}
\usepackage{eso-pic}
\AddToShipoutPictureFG*{\AtPageLowerLeft{\put(\LenToUnit{0.5\paperwidth},\LenToUnit{0.4in}){\makebox[0pt][c]{\parbox[b]{\textwidth}{\centering\footnotesize This work has been submitted to the IEEE for possible publication. Copyright may be transferred without notice, after which this version may no longer be accessible.}}}}}
\begin{document}
\ninept
\maketitle

\begin{abstract}
    Spatial voice conversion (SVC) is a task to convert only the target speaker's voice, preserving spatial information and non-target signals. In this paper, we propose graph neural network-based modeling for SVC. Conventional work introduced a blind source separation, voice conversion (VC), and remix cascade. However, it relies on a known steering vector, and deep learning approaches without it remain largely unexplored. Our method models a multi-microphone scene as a graph, with sources as nodes and propagation as edges. A graph neural network jointly infers clean-source representations and propagation descriptors from multi-channel observations alone, in a single forward pass.
    Experimental results indicate that, in a MUSHRA test with fixed ground-truth utterances and varying propagation, spatial consistency approaches the hidden reference at reflection coefficients $r=0.1$ and $0.5$ (84.0 vs.\ 87.5 at $r=0.1$), suggesting a viable approach to SVC.
    At $r=0.9$, it drops to 26.5, below both anchors.
\end{abstract}

\vspace{-1mm}
\section{Introduction}
\begin{figure}[t]
  \centering
  \includegraphics[width=\columnwidth]{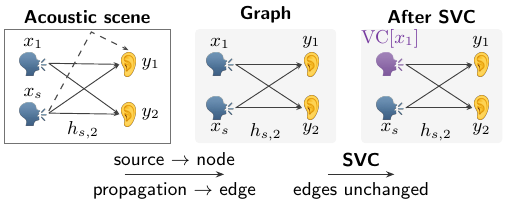}
  \caption{Sources as nodes, propagation as edges: the acoustic scene (left) is modeled as a graph (middle). SVC acts on the graph by converting only the target node $x_1$ (right); all other nodes and all edges are unchanged.}
  \label{fig:concept}
\end{figure}

\vspace{-1mm}
Real speech is spatial: speakers' positions and spatial propagation jointly determine the signal (Fig.~\ref{fig:concept}), helping listeners separate and focus on a target speaker, an ability perceptually anchored in the cocktail party effect~\cite{cherry1953}. The ability to recover the source and spatial propagation within such observations thus contributes to applications such as controllable spatial-audio editing and virtual-space communication~\cite{gupta2022hearables, harma2004araudio, valimaki2015assisted, alex2017parametric}.

Seki et al.\ proposed spatial voice conversion (SVC)~\cite{seki2024svc}: convert only the target speaker's timbre while preserving their spatial information, along with the non-target speakers' speech and spatial structure. They proposed a cascade of blind source separation (BSS)~\cite{ono2011auxiva}, single-channel voice conversion (VC)~\cite{popov2022diffvc,liu2024seedvc}, and remix that separates the observation into sources, applies VC to the target speaker's clean speech, and reconstructs the multi-channel signal. This abstracts into SVC's basic paradigm: a \textit{clean source} for VC, and a matching \textit{source-to-microphone propagation} for spatial remix.

This paradigm still depends on a spatial prior beyond its two objects: Seki et al.'s cascade relies on a known steering vector, unavailable at inference; estimating it~\cite{grumiaux2022sslsurvey} propagates localization error into separation~\cite{sivasankaran2020locerr}. What we change is this paradigm's dependence on that prior: without speaker coordinates or steering vectors, can the two objects be jointly recovered from multi-channel observations alone?

In this paper, we propose an approach to SVC based on graph neural networks (GNNs)~\cite{tzirakis2021,hao2022,levi2025peerrtf,grinstein2023gnnssl,zhou2021GNN,gat2018}, conceptually shown in Fig.~\ref{fig:concept}. One graph carries both objects: each speaker is a node and each source-to-microphone propagation path is an edge. From multi-channel observations alone, representations corresponding to the clean-source and spatial propagation are learned. Inference is joint: one forward pass over a shared representation yields both, training in separate phases; the former feeds VC, the latter spatial remix, forming an observation-only pipeline. By evaluating separation quality, the decodability of the propagation information, and spatial-preservation capability, we preliminarily validate this pipeline as a viable approach to observation-only SVC, and report its current boundaries\footnote{Implementation and default hyperparameters will be made publicly available upon acceptance.}.

\vspace{-1.5ex}
\section{Problem Formulation of SVC}\vspace{-1mm}
\label{sec:problem}
In a reverberant room, \KSpeaker{} speakers' voices are recorded by \MMic{} synchronized microphones, so any inter-channel delay originates from propagation alone. Assume each scene is static in geometry and room acoustics; each speaker-to-microphone path is one time-invariant room impulse response (RIR) $\RIR{s}{m}$, and the observation at microphone $m$ is
\begin{equation}
    \label{eq:obs}
    \MicObservation{m} = \sum_{s=1}^{S} \RIR{s}{m} * \SpeakerSignal{s}, \quad m = 1, \dots, M,
\end{equation}
where $\SpeakerSignal{s}$ is the source signal of speaker $s$ and $*$ denotes convolution. The goal is to apply a timbre conversion operator $\VC{\cdot}$ only to the target speaker's signal $\SpeakerSignal{1}$ while preserving its spatial cues:
\begin{equation}
    \label{eq:svc}
    \VCObservation{m} = %
    \RIR{1}{m} * \VC{\SpeakerSignal{1}} %
    + \sum_{s=2}^{S} \RIR{s}{m} * \SpeakerSignal{s}. %
\end{equation}

\section{Proposed Method}\vspace{-1mm}
\label{sec:method}
\begin{figure*}[t!]
  \centering
  \includegraphics[width=\textwidth]{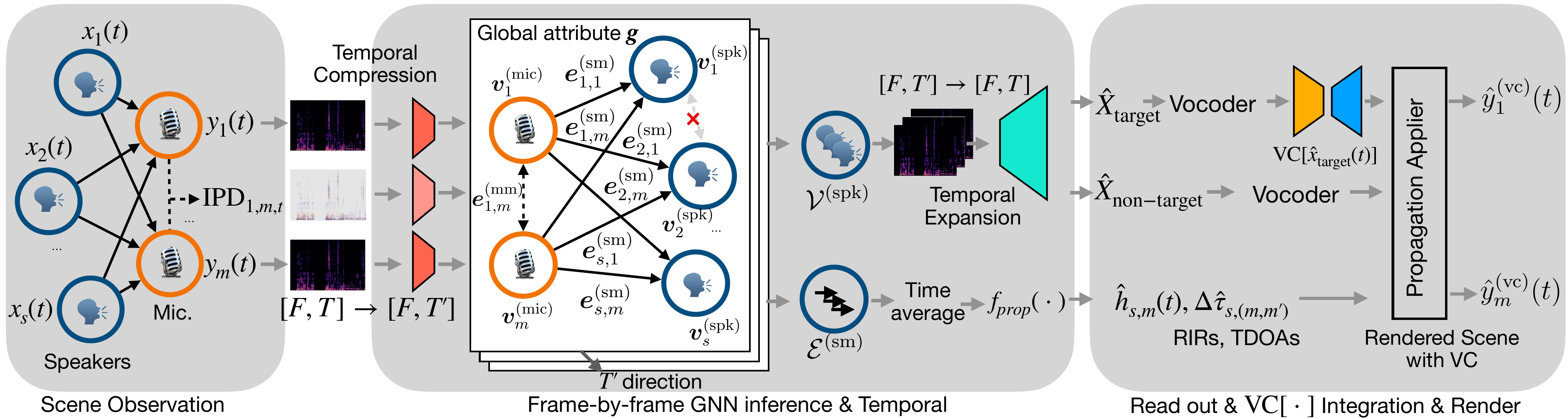}

  \caption{Three panels: multi-channel observation to graph, GNN backbone, and rendering the SVC scene, where $\EstVCObservation{m}$ denotes the prediction of the ideal $\VCObservation{m}$ in Eq.~(\ref{eq:svc}).}
  \label{fig:graph}
\end{figure*}

\setlength{\abovedisplayskip}{3.0pt plus 1pt minus 2pt}
\setlength{\belowdisplayskip}{3.0pt plus 1pt minus 2pt}
\setlength{\abovedisplayshortskip}{2.5pt plus 1pt minus 1pt}
\setlength{\belowdisplayshortskip}{3.5pt plus 1pt minus 1pt}

Figure~\ref{fig:graph} summarizes observation abstraction, graph inference, and the two readouts. A physical speaker--microphone graph carries \KSpeaker{} speakers to \MMic{} observations. The short-time Fourier transform (STFT) of the observed signals, $\{\bm{Y}_m\}_{m=1}^{M}$, where $\bm{Y}_m = \STFT{\MicObservation{m}} \in \mathbb{C}^{F\times T}$, is computed in advance. $F$ and $T$ indicate the number of frequency bins and STFT frames, respectively. Their magnitudes and their inter-channel phase differences (IPDs)~\cite{wang2019ipd} enter separate temporal compressors to obtain features in $\mathbb{R}^{F\times T'}$, where $T' < T$.
The GNN infers speaker nodes and speaker--microphone edges from microphone nodes and microphone-pair edges.
A temporal expander restores $T$ frames for vocoder reconstruction and voice conversion; the propagation decoder $\PropDecoder$ decodes RIRs and time differences of arrival (TDOAs). The applier then filters, delays, and sums the sources back into observations.

\subsection{Scene Graph Construction and Initialization}
\label{ssec:graph}

\textbf{Scene graph.}
The middle %
panel in Fig.~\ref{fig:graph} shows each compressed-frame heterogeneous graph~\cite{battaglia2018gn}
\begin{equation}
    \label{eq:graph}
    \ObservationGraph=\bigl\{\MicNodeSet,\ \MicMicEdgeSet,\ \SpkNodeSet,\ \SpkMicEdgeSet,\ \RoomAttributeG\bigr\},
\end{equation}
where $\MicNodeSet=\{\bm v_m^{(\mathrm{mic})}\}_{m=1}^{M}$ are microphone nodes, each a read-only slot for the magnitude spectrum observed at one physical microphone; $\SpkNodeSet=\{\bm v_s^{(\mathrm{spk})}\}_{s=1}^{S}$ are speaker nodes, each a latent slot for the clean-source representation made available to VC; $\MicMicEdgeSet=\{\MMEdgeEmb{m}{m'}\}_{1\le m<m'\le M}$ are microphone--microphone edges, each a read-only slot for the observed IPD of one microphone pair; $\SpkMicEdgeSet=\{\EdgeEmb{s}{m}\}_{1\le s\le S,\ 1\le m\le M}$ are speaker--microphone edges, each a latent slot for one physical propagation path $\RIR{s}{m}$ whose final state is termed the propagation descriptor. $\RoomAttributeG$ is a graph-level state, one per scene, that the microphone nodes and microphone--microphone edges update over $T'$ and that in turn conditions the updates of the speaker nodes and speaker--microphone edges. As a design intention, we hope it gathers the room-level conditions that cannot be attributed to any single speaker--microphone pair.

\textbf{Initialization.}
For initialization, at frame $t$, microphone $m$ has complex STFT $\bm{Y}_{m,t}$; pair $(m,m')$ has IPD $\operatorname{IPD}_{m,m',t}=\angle\bm Y_{m,t}-\angle\bm Y_{m',t}$ wrapped to $(-\pi,\pi]$. Temporally compressed magnitudes $\tilde{\bm Y}_{m,t'}$ initialize microphone nodes and affine-projected compressed IPDs initialize $\MMEdgeEmb{m}{m'}$. All non-global components are frame-local, and no edge type joins speaker to speaker, since Eq.~(\ref{eq:obs}) couples sources only to microphones.
At the first compressed frame, gradient-free $k$-means computes
\begin{align}
    \label{eq:kmeans-init}
    \{\bm c_s\}_{s=1}^{S}
                                 & =\operatorname{KMeans}(\{\tilde{\bm Y}_{m,1}\}_{m=1}^{M}), \nonumber \\
    \bm v_s^{(\mathrm{spk})}(t') & =\bm c_s,
    \qquad t'=1,\ldots,T',
\end{align}
then broadcasts centroids over $t'$. Speaker--microphone edges and $\RoomAttributeG$ are initialized to zero.

Microphone and speaker node representations are also concatenated with Laplacian positional encoding (LapPE)~\cite{dwivedi2020lappe}, obtained via a shared affine projection of graph-Laplacian eigenvectors, and a learnable type embedding.

\subsection{Temporal Compression and Graph Inference}
\label{ssec:components}
\textbf{Temporal compression.}
Magnitude and IPD compressors are architecturally identical but independently parameterized, each mapping every $\CompressKernel$ consecutive frames to one compressed frame. For magnitude, $\tilde{\bm Y}_m=\operatorname{Compress}_{\CompressKernel}(|\bm Y_m|)$,
reducing $T$ to $T'$; the IPD branch yields $\widetilde{\operatorname{IPD}}_{m,m',t'}$. A temporal expander mirrors compression with matching kernel and stride, mapping $T'$ to $T$.

Building on the Graph Attention Network (GAT)~\cite{gat2018}, the $\GATHeadsNum$-head operator takes query-node $\bm q$, neighbor-node $\{\bm v_j\}_{j=1}^{N}$, and incident-edge $\{\bm e_j\}_{j=1}^{N}$ states, with fixed nonlinearity $\sigma$, where $\Vert$ denotes concatenation:
\begin{equation}
    \label{eq:gat-score}
    \begin{aligned}
         & a_j^{(h)}=\sigma \!\bigl({\bm a^{(h)}}^{\!\top}\!\Concat(\Wq^{(h)}\bm q,\Wk^{(h)}\bm v_j,\We^{(h)}\bm e_j)\bigr),                                                   \\
         & \alpha_j^{(h)}=\softmax_{j}(a_j^{(h)}),                                                                                                                             \\
         & \mathrm{GAT}\!\left(\bm q;\{\bm v_j,\bm e_j\}_{j=1}^{N}\right)\triangleq\ConcatOp_{h=1}^{\GATHeadsNum}\!\Bigl(\!\sum_{j=1}^{N}\alpha_j^{(h)}\Wv^{(h)}\bm v_j\Bigr).
    \end{aligned}
\end{equation}
Learned projections and score vectors make incident edges part of attention scoring; $\mathrm{GAT}^{(\mathrm{spk})}$ and $\mathrm{GAT}^{(g)}$ use independent learnable parameter sets to update speaker nodes through speaker--microphone edges and $\RoomAttributeG$ through aggregated microphone--microphone edges, respectively.

\label{sssec:cfa}
Within-frame updates leave inter-frame relations unseen; Cross-Frame Attention (CFA), following Vaswani et al.~\cite{vaswani2017attention}, applies multi-head self-attention with sinusoidal positional encoding along $t'$.
For slot $s$, $\SpkSeq{s}=[\bm v_s^{(\mathrm{spk})}(1),\ldots,\bm v_s^{(\mathrm{spk})}(T')]$ is the ordered CFA input.

\textbf{Inferring source-signal features.}
Algorithm~\ref{alg:inference} repeats $B$ blocks on the initialized graph, each with $\GATCFARatio$ GAT sublayers followed by one CFA sublayer. Within each GAT sublayer, speaker nodes and $\RoomAttributeG$ update before the propagation edges, so an edge accumulates what its endpoints already explain; the independently parameterized multi-layer perceptron (MLP) $\operatorname{MLP}^{(\mathrm{e_{sm}})}$ updates those edges.
\label{ssec:algorithm}
\begin{algorithm}[h!]
    \caption{Backbone update order. The framewise global update is $\bm u^{(g)}$; primes denote intermediate speaker states; $\Wr^{(\mathrm{spk})}$, $\Wr^{(g)}$, and $\Winj$ are learned projections.}
    \label{alg:inference}
    \begin{algorithmic}[1]
        \Require the graph $\ObservationGraph$ after initialization and LapPE
        \Ensure the updated $\ObservationGraph$ after the $B$ blocks
        \State $\MMEdgeEmbAgg{m}\gets\sum_{m'\neq m}\MMEdgeEmb{m}{m'}$ for every $m$, with $\MMEdgeEmb{m}{m'}=\MMEdgeEmb{m'}{m}$; fixed thereafter
        \For{each of the $B$ blocks}
        \For{$\GATCFARatio$ GAT sublayers}
        \State $\bm v_s'\gets\sigma\bigl(\mathrm{GAT}^{(\mathrm{spk})}(\bm v_s^{(\mathrm{spk})};\{\bm v_m^{(\mathrm{mic})},\EdgeEmb{s}{m}\}_{m=1}^{M}\bigr)$
        \Statex \phantom{$\bm v_s'\gets\sigma\bigl($}${}+\Wr^{(\mathrm{spk})}\bm v_s^{(\mathrm{spk})}\bigr)$
        \State $\bm u^{(g)}(t')\gets\mathrm{GAT}^{(g)}\bigl(\RoomAttributeG;\{\bm v_m^{(\mathrm{mic})}(t'),\MMEdgeEmbAgg{m}(t')\}_{m=1}^{M}\bigr)$
        \State $\RoomAttributeG'\gets\sigma\bigl(T'^{-1}\textstyle\sum_{t'=1}^{T'}\bm u^{(g)}(t')+\Wr^{(g)}\RoomAttributeG\bigr)$
        \State ${\EdgeEmb{s}{m}}'\gets\operatorname{MLP}^{(\mathrm{e_{sm}})}\!\bigl(\Concat(\EdgeEmb{s}{m},\bm v_s',\bm v_m^{(\mathrm{mic})},\MMEdgeEmbAgg{m},\RoomAttributeG')\bigr)$
        \State $\bm v_s''\gets\bm v_s'+\Winj\RoomAttributeG'$
        \State write back $(\bm v_s^{(\mathrm{spk})},\EdgeEmb{s}{m},\RoomAttributeG)\gets(\bm v_s'',{\EdgeEmb{s}{m}}',\RoomAttributeG')$
        \EndFor
        \State $\SpkSeq{s}\gets\operatorname{CFA}(\SpkSeq{s})$
        \EndFor
    \end{algorithmic}
\end{algorithm}
It returns a graph sequence for readout. Message-function and readout-head parameter counts depend only on feature dimensions; $S$ and $M$ instantiate nodes and edges, not feature channels.

\subsection{Readout and Rendering}
\label{ssec:readout}

\textbf{Estimating source signals.}
\label{sssec:source-readout}
The source readout expands $\SpkSeq{s}$ from $T'$ to $T$ frames and predicts the linear-frequency STFT magnitude $\EstMag{s}$. At inference, a fixed mel projection converts $\EstMag{s}$ to log-mel input for frozen HiFi-GAN~\cite{kong2020hifigan}, which synthesizes $\EstSource{s}$, speaker $s$'s estimated waveform. The applier allows voice-converted replacement before rendering.

\textbf{Estimating RIRs.}
\label{sssec:prop-readout}
Under the static-scene assumption, the propagation readout time-averages each path descriptor,
\begin{equation}
    \label{eq:edgebar}
    \EdgeEmbBar{s}{m}
    =\frac{1}{T'}\sum_{t'=1}^{T'}\EdgeEmb{s}{m}(t').
\end{equation}
$\PropDecoder$ combines $\EdgeEmbBar{s}{m}$ with the final global attribute $\RoomAttributeG$ to form a zero-delay RIR of length $\TauMax$ via inverse real fast Fourier transform (IRFFT), where $\sigma_+$ denotes a nonnegativity-enforcing nonlinearity:
\begin{align}
    \widehat A_{s,m}      & =\sigma_+\!\left(
    \operatorname{MLP}_{\mathrm{mag}}\!\left(
    \Concat(\EdgeEmbBar{s}{m},\RoomAttributeG)\right)
    \right), \nonumber                                                   \\
    \widehat\varphi_{s,m} & =\operatorname{MLP}_{\mathrm{phase}}\!\left(
    \Concat(\EdgeEmbBar{s}{m},\RoomAttributeG)\right), \nonumber         \\
    \EstRIR{s}{m}         & =\operatorname{IRFFT}\!\left(
    \widehat A_{s,m}\exp(i\widehat\varphi_{s,m});\,n=\TauMax
    \right). \label{eq:rir-head}
\end{align}
Here $\widehat A_{s,m}$ and $\widehat\varphi_{s,m}$ are frequency-response magnitude and phase.
For $m<m'$, a shared TDOA head reads two descriptors, without using $\RoomAttributeG$:
\begin{equation}
    \label{eq:tdoa-head}
    \begin{split}
        \EstTDOA{s,m,m'}
        =\operatorname{MLP}_{\mathrm{tdoa}}\!\bigl(
        \bigl[
            \EdgeEmbBar{s}{m}\Vert
            \EdgeEmbBar{s}{m'}\Vert
            \EdgeEmbBar{s}{m}-\EdgeEmbBar{s}{m'}
            \bigr]\bigr).
    \end{split}
\end{equation}
Zero-delay RIRs carry filtering, reverberation, coloration, and level; pairwise TDOAs carry relative arrival. Speaker-node and propagation-edge readouts respectively provide clean sources and spatial remix paths.

\textbf{Reconstructing observed signals.}
\label{sssec:applier}
The applier is differentiable and parameter-free. It renders arbitrary per-speaker waveforms $\{\ApplierInput{s}\}_{s=1}^{S}$ through decoded RIRs and TDOAs:
\begin{equation}
    \label{eq:applier}
    \EstMicObservation{m}=\Bigl[\sum_{s=1}^{S}\FracDelay\!\left(\ApplierInput{s}*\EstRIR{s}{m},\ \delta_{s,m}\right)\Bigr]_{1:T_{\mathrm{wav}}}.
\end{equation}
Here $\delta_{s,m}$ is a fractional TDOA-derived sample delay, zero at the reference microphone. $\FracDelay$ linearly interpolates at $t-\delta_{s,m}$ and is differentiable except at integer grid points.

\subsection{Supervision}
\label{ssec:training}

Our preliminary experiments found joint optimization of source separation and explicit propagation decoding difficult and unstable, so we use two phases.

\textbf{Phase~1: whole pipeline training.}
\label{sssec:phase1}
Phase~1 trains compressors and the GNN backbone; with Remix Consistency, it also trains $\PropDecoder$:
\begin{equation}
    \label{eq:loss-phase1}
    \LossPhaseOne
    =\WtSep\LossSep
    +\WtMRSTFT\LossRemixMRSTFT
    +\WtIPD\LossRemixIPD,
\end{equation}
where the terms supervise source estimation and spectral and spatial Remix Consistency. $\LossSep$ is the mean absolute error (MAE) between $\EstMag{s}$ and ground-truth (GT) clean-source magnitude $\bm X_s=|\STFT{\SpeakerSignal{s}}|$ under permutation-invariant training (PIT)~\cite{yu2017pit}:
\begin{equation}
    \label{eq:loss-sep}
    \LossSep
    =\min_{\pi\in\Pi_S}\frac{1}{S}\sum_{s=1}^{S}
    \operatorname{MAE}\!\left(
    \EstMag{s},\bm X_{\pi(s)}
    \right).
\end{equation}
Here $\Pi_S$ contains all speaker-slot permutations. %
This supplies aligned GT dry sources to Eq.~(\ref{eq:applier}), supervising propagation. %

The multi-resolution STFT (MR-STFT) loss $\LossRemixMRSTFT$~\cite{yamamoto2020pwg} compares rendered and observed speaker-summed mixture magnitudes. Unlike waveform comparison, pairwise IPD needs neither a reference microphone nor common absolute-arrival-time supervision. Prior IPD losses~\cite{hernandez2024itd} compare angles; ours compares unit phasors, avoiding the $\pm\pi$ wrap. At resolution $p$, observed and rendered complex STFTs are $\bm Y_m^{(p)}$ and $\hat{\bm Y}_m^{(p)}$; $\overline{(\cdot)}$ and $\odot$ denote conjugation and the Hadamard product. Define $\PhaseAgree{\bm U}{\bm Q}=\IPDNormalize(\bm U\odot\overline{\bm Q})$, where $\IPDNormalize(\bm U)=\bm U/|\bm U|$; for $m<m'$, let $\IPDCrossSpec{m}{m'}{p}=\PhaseAgree{\bm Y_m^{(p)}}{\bm Y_{m'}^{(p)}}$ and $\hat{\bm C}_{m,m'}^{(p)}=\PhaseAgree{\hat{\bm Y}_m^{(p)}}{\hat{\bm Y}_{m'}^{(p)}}$. The pairwise IPD loss is
\begin{align}
    \IPDPairLoss{m}{m'}{p}
     & =\frac{
            \left\langle
            \IPDEnergyWeight{m}{m'}{p},
            \bm 1-\operatorname{Re}\bigl[\PhaseAgree{\hat{\bm C}_{m,m'}^{(p)}}{\IPDCrossSpec{m}{m'}{p}}\bigr]
            \right\rangle_{\mathrm F}
        }{
            \left\langle
            \IPDEnergyWeight{m}{m'}{p},\bm 1
            \right\rangle_{\mathrm F}
        }, \nonumber \\
    \IPDEnergyWeight{m}{m'}{p}
     & =\left|\bm Y_m^{(p)}\right|
    \odot\left|\bm Y_{m'}^{(p)}\right|.
    \label{eq:ipd-pairloss}
\end{align}
Here $\langle\cdot,\cdot\rangle_{\mathrm F}$ is the Frobenius inner product. $\LossRemixIPD$ averages within-sample ratios over valid resolutions, microphone pairs, and batch items; observed-energy weights downweight low-energy bins with uninformative phase. Thus, Remix Consistency constrains magnitude and spatial phase.

\textbf{Phase~2: propagator-only training.}
\label{sssec:phase2}
Phase~2 freezes compressors, GNN backbone, and source branch, then trains a separate $\PropDecoder$ from random initialization. The frozen source branch uses PIT to align descriptors with GT speaker order. Targets are zero-delay-aligned GT RIRs and TDOAs computed from corresponding unaligned GT RIR pairs:
\begin{equation}
    \label{eq:loss-phase2}
    \mathcal L_{\mathrm{Phase2}}
    =w_{\mathrm{mr}}\LossRIRSpec
    +w_{\mathrm{edc}}\LossEDC
    +w_{\mathrm{tdoa}}\LossRIRTDOA
    +w_{\mathrm{sp}}\LossRIRSparse.
\end{equation}
The terms compare predicted and GT RIRs by MR-STFT, their Schroeder energy-decay curves by decibel-domain MAE~\cite{schroeder1965}, and predicted and GT pairwise TDOAs by MAE. %
The Phase~2 probe reads frozen propagation representations from backbones trained with and without Remix Consistency. GT dry sources, RIRs, and TDOAs are training-only. Only the multi-channel observation and known $S$ and $M$ enter inference. One pass jointly produces clean-source outputs and propagation descriptors.

\setlength{\abovedisplayskip}{6.5pt plus 1.5pt minus 2pt}
\setlength{\belowdisplayskip}{6.5pt plus 1.5pt minus 2pt}
\setlength{\abovedisplayshortskip}{3pt plus 1pt minus 1pt}
\setlength{\belowdisplayshortskip}{4pt plus 1pt minus 1pt}

\section{Experiments and Evaluation}
\label{sec:exp}
To verify the viability of the proposed method, we conducted both objective and subjective evaluations.
\vspace{-1.25ex}
\subsection{Experimental Setup}
\textbf{Dataset.}
\label{ssec:dataset}
Each scene has $S=2$ speakers (VC target/non-target) and an $M=2$ microphone array. Room geometry ($9.0\times7.5\times3.5$\,m), speaker-to-array-center distance ($2.0$\,m), microphone spacing ($15$\,cm, omnidirectional, mimicking the human ears without HRTF), and utterance overlap ($50$\%) are fixed; the reflection coefficient $r$, two azimuths (uniform $[-90^\circ,90^\circ]$%
), identities, and utterances vary.
\textit{nonpara30} JVS utterances~\cite{takamichi2019jvs} and pyroomacoustics~\cite{scheibler2018pyroomacoustics} image-source RIRs %
instantiate Eq.~(\ref{eq:obs}).
$100$ speakers are split $70/15/15$ into gender-stratified training, validation, and test sets without leakage.

Training uses $r\in\{0.2,0.4,0.6,0.7\}$, validation uses $r\in\{0.3,0.8\}$, and testing uses nine values $r=0.1,\ldots,0.9$.

\textbf{Model configurations.}
\label{ssec:modelconfig}
The $B=8$-block backbone uses $\GATCFARatio=2$ GAT per block with $\TauMax{=}4096$; remaining hyperparameters are provided in the accompanying code.
``Remix-on'' and ``remix-off'' share architecture but differ in the Phase~1 objective.
Remix-on enables both Remix Consistency terms, while remix-off uses $\LossSep$ alone.
Seed-VC~\cite{liu2024seedvc} was used as $\VC{\cdot}$.

\textbf{Objective evaluations.}
Table~\ref{tab:objective} reports results aggregated over $100$ scenes $\times$ $2$ speakers/scene per $r$.

SI-SDR~\cite{leroux2019sisdr} compares the vocoder output with the GT dry sources after PIT alignment; character error rate (CER) scores Whisper large-v3~\cite{radford2023whisper} transcripts of the separated speech against the GT transcripts. Following Seki et al.~\cite{seki2024svc}, the per-scene log-determinant divergence (LDD)~\cite{kulis2009bregman} $D(\mathrm{Ideal}\!\to\!\mathrm{ours})$ between spatial covariance matrices scores our full chain, where Ideal renders Eq.~(\ref{eq:svc}) from the GT RIRs and non-target sources with Seed-VC as $\VC{\cdot}$. Coefficient of determination $R^2$ evaluates decoded pairwise TDOA between the two microphones against GT. Propagation results are decoded by the supervised $\PropDecoder$ trained under the Phase-2 protocol of Sec.~\ref{sssec:phase2}; the MOS stimuli use the remix-on model and its decoder.

\textbf{Subjective metrics.}
\label{ssec:mos}
We also designed MUSHRA-style~\cite{itu2015mushra} subjective listening tests.
We recruited $100$ Japanese-proficient listeners for $25$ MUSHRA~\cite{itu2015mushra} batches, each with $3$ scenes, one per $r\in\{0.1,0.5,0.9\}$. Following the SVC goal in Sec.~\ref{sec:problem}, they rated the model's SVC ability on (i) Spatiality and (ii) BSS and voice conversion pureness. Each batch includes reference (upper-limit) and anchor (lower-limit) audio. \textit{webMUSHRA}~\cite{schoeffler2018webmushra} shows every audio clip; its continuous $0$--$100$ scale has five labeled segments. The reported MOS are raw data: no listener was screened out, and the stimuli use the remix-on configuration.

\vspace{-1.5ex}
\subsection{Objective evaluation}

We test whether the recovered signal and the propagation stay accurate as $r$ grows (Table~\ref{tab:objective}).
Remix-on improves TDOA~$R^2$ and LDD at every $r$ while matching remix-off in SI-SDR/CER, and both stay accurate through $r=0.5$, degrading mainly at $r=0.9$.

\label{ssec:results}

\vspace{-1.5ex}
\subsection{Subjective evaluation}

\subsubsection{Spatiality}
\vspace{-1ex}
First, we test whether the estimated propagation preserves direction, distance, and room response against an explicit reference.
Ground-truth utterances are fixed and only propagation varies: (i) \textbf{Reference}, observed signal $\{\MicObservation{m}\}_{m=1}^{M}$; (ii) \textbf{hidden reference}, same as Reference, presented anonymously; (iii) \textbf{ours}, Eq.~(\ref{eq:applier}) with $\ApplierInput{s}=\SpeakerSignal{s}$, estimated $\{\EstRIR{s}{m}\}$ and $\delta_{s,m}$; (iv) \textbf{zero-TDOA anchor}, ground-truth $\{\RIR{s}{m}\}$ with $\delta_{s,m}=0$; (v) \textbf{foreign-scene anchor}, another scene's ground-truth RIRs and TDOAs at the same $r$.
Ours nears the hidden reference at $r=0.1/0.5$ but falls below both anchors at $r=0.9$ (Table~\ref{tab:mos}).
In summary, the learned propagator renders credible spatial cues at $r=0.1$ and $0.5$ but collapses at $r=0.9$.

\vspace{-2.5ex}
\subsubsection{BSS and voice conversion pureness}
Second, we test whether separation avoids leaking the non-target speaker's timbre into the converted voice.
Stimuli were rated absolutely, without a displayed reference: (i) \textbf{Reference}, ideal SVC output $\{\VCObservation{m}\}_{m=1}^{M}$ of Eq.~(\ref{eq:svc}); (ii) \textbf{hidden reference}, same as Reference, presented anonymously; (iii) \textbf{vocoder-matched ideal}, $\SpeakerSignal{1}$ replaced by its log-mel projection reconstructed with HiFi-GAN~\cite{kong2020hifigan}; (iv) \textbf{ours}, Eq.~(\ref{eq:applier}) with $\ApplierInput{1}=\VC{\EstSource{1}}$, $\ApplierInput{s}=\EstSource{s}$ ($s\ge2$); (v) \textbf{BSS anchor}, $\SpeakerSignal{1}$ replaced by its equal-RMS sum with $\SpeakerSignal{2}$.
Ours beats the BSS anchor at $r=0.1/0.5$ but not at $r=0.9$, staying below the hidden reference and the vocoder-matched ideal throughout (Table~\ref{tab:mos}).
In summary, separation bounds cross-speaker leakage better than deliberate mixing at $r=0.1$ and $0.5$, but not at $r=0.9$.

\begin{table}[t]
  \caption{Results at three of the nine test reflection coefficients. MOS cells are mean $\pm$ sample standard deviation over 100 listeners; bold marks the highest mean per column, excluding the hidden reference and the vocoder-matched ideal.}
  \label{tab:objective}
  \label{tab:mos}
  \centering
  \small\renewcommand{\arraystretch}{1.02}
  \setlength{\tabcolsep}{1.8mm}
  \begin{tabular}{@{}lrrr@{}}
    \toprule
                                 & $r=0.1$                  & $r=0.5$                  & $r=0.9$                  \\
    \midrule
    \multicolumn{4}{l}{\textit{Objective (remix-on\,/\,remix-off)}}                                               \\
    SI-SDR (dB, $\uparrow$)      & 13.6 / 14.1              & 13.7 / 13.6              & 6.83 / 6.73                \\
    CER ($\downarrow$)  & 0.17 / 0.18              & 0.15 / 0.18              & 0.29 / 0.31              \\
    LDD ($\downarrow$)           & 14.2 / 93.8              & 19.2 / 101.1             & 105.5 / 173.9            \\
    TDOA $R^2$ ($\uparrow$)      & 1.00 / 0.64            & 1.00 / 0.87            & 0.98 / 0.79            \\
    \midrule
    \multicolumn{4}{l}{\textit{Do-nothing floor (unprocessed mixture)}}                                           \\
    SI-SDR (dB, $\uparrow$)      & $-7.68$                  & $-6.65$                  & $-10.61$                 \\
    CER ($\downarrow$)           & 1.024                    & 1.000                    & 1.006                    \\
    \midrule
    \multicolumn{4}{l}{\textit{Spatiality ($\uparrow$)}}                                          \\
    ours                         & \textbf{84.0}${\pm}$16.3 & \textbf{83.0}${\pm}$16.8 & 26.5${\pm}$20.8          \\
    hidden reference             & 87.5${\pm}$14.7          & 86.6${\pm}$15.4          & 85.5${\pm}$16.6          \\
    zero-TDOA anchor             & 61.3${\pm}$23.4          & 63.9${\pm}$21.7          & \textbf{73.4}${\pm}$20.5 \\
    foreign-scene anchor         & 62.5${\pm}$21.8          & 58.9${\pm}$24.4          & 70.2${\pm}$21.8          \\
    \midrule
    \multicolumn{4}{l}{\textit{BSS and voice conversion pureness ($\uparrow$)}}                            \\
    ours                         & \textbf{59.8}${\pm}$22.4 & \textbf{55.2}${\pm}$22.2 & 28.7${\pm}$22.3          \\
    hidden reference             & 85.0${\pm}$16.8          & 86.0${\pm}$16.1          & 84.0${\pm}$17.9          \\
    vocoder-matched ideal        & 80.9${\pm}$19.5          & 81.5${\pm}$20.1          & 80.8${\pm}$20.5          \\
    BSS anchor                   & 49.6${\pm}$27.2          & 48.1${\pm}$26.7          & \textbf{53.7}${\pm}$25.7 \\
    \bottomrule
  \end{tabular}
\end{table}

Both evaluations support the method's viability at $r=0.1$ and $0.5$.

\vspace{-2ex}
\section{Conclusion \& Limitations}
\label{sec:conclusion}

We proposed a GNN-based method for observation-only joint source--propagation estimation; with fixed ground-truth utterances and varying propagation, the output's spatial consistency approaches the hidden reference at $r=0.1$ and $0.5$, where BSS/voice-conversion pureness also scores above its anchor.

Nevertheless, every metric except TDOA $R^2$ degrades markedly at $r=0.9$, above the trained range; addressing this degradation is future work.
Moreover, the $\PropDecoder$ architecture depends on hyperparameter $\TauMax$, whose value determines decoder layer structure and may limit spatial capability. We therefore do not consider the current design optimal. Finally, all results use one simulated room, $S=M=2$, and one Japanese corpus; other geometries and graph topologies remain unexplored.

\clearpage
\vspace{-1.5ex}
\section{Acknowledgments}
This work was supported by JST Moonshot R\&D Grant Number JPMJMS2011. The authors declare no conflicts of interest.
\vspace{-1.5ex}
\section{Compliance with Ethical Standards}
This study received ethical approval from Keio University.
\let\origthebibliography\thebibliography
\renewcommand{\thebibliography}[1]{\origthebibliography{#1}\setlength{\itemsep}{0pt}\setlength{\parsep}{0pt}}
\bibliographystyle{IEEEbib}
\bibliography{refs}
\end{document}